\documentclass[a4paper,11pt]{article}
\usepackage{pos}
\usepackage{wrapfig}
\title{Nanowire-Based Thermal Interconnects for Enhanced Thermal Management in High-Density Modules}

\author[a]{P.~Majumdar}
\author[a]{A.~Gorane}
\author*[a]{J.~Weick}
\author[b]{M.~Vicente Barreto Pinto}
\author[a]{A.~Sharma}
\author[a]{D.~Dannheim}
\author[a]{P.~Riedler}

\affiliation[a]{CERN,\\
  Esplanade des Particules 1, 1211 Geneva 23, Switzerland}

\affiliation[b]{Geneva Connection Technologies}

\emailAdd{julian.weick@cern.ch}

\abstract{Future silicon trackers need modules that are light, well cooled and mechanically robust, yet the interfaces that hold chips in place and carry their heat away usually trade thermal performance against mechanical strength or process complexity. We explore a different approach: a metallic nano-wire tape that bonds ASICs directly to their support, combining thermal contact, mechanical attachment and, optionally, an electrical connection in a single thin layer. Two bonding routes were established in-house, a fully metallic sintered bond and a glue-assisted bond. The sintered bond outperforms a commercial thermal paste, beats a commercial thermal tape by more than an order of magnitude, and holds so firmly that the silicon breaks before the joint does. Even with a standard epoxy, adding nano-wire tape roughly halves the temperature difference. These first results point towards a module concept in which the bonding layer takes over part of the role traditionally played by the PCB.}

\FullConference{
}

\begin{document}
\maketitle

\section{Introduction}

Silicon tracking and vertex detectors for future high-energy physics (HEP) experiments
require fine spatial resolution, efficient heat removal and minimal
material~\cite{ecfa}. Heat must be transferred from the devices to cooling structures
through thin, reliable interfaces, which ideally also provide a mechanical and, optionally, an electrical connection. In irradiated sensors in particular, the leakage-current heating grows with temperature and can lead to thermal runaway~\cite{beck2020}, which makes thermal management even more important.

Thermal interface materials for microelectronics are reviewed in~\cite{prasher}. Thermal conduction in Cu nano-wire (NW)
arrays has been studied in~\cite{barako}, and sintered silver joints are discussed as
interconnect material in~\cite{siow}. Joining technologies based on metal NWs are
described in~\cite{nanowired}.

This paper presents a concept study of a metallic NW tape as an interface between a
silicon device, for example an ASIC, and a heat sink or mechanical support. It aims to
improve the thermal bonding while at the same time providing mechanical stability. Two
in-house bonding routes, a sintered and a glue-assisted one, are compared in pulsed-heating
measurements with a commercial thermal paste, a commercial thermal tape and the adhesive
Araldite 2011. The mechanical adhesion of the sintered route is shown in destructive tests.

\section{Nano-wire tape and bonding}
\label{sec:bonding}

\begin{figure}[htbp]
\centering
 \includegraphics[width=0.38\textwidth]{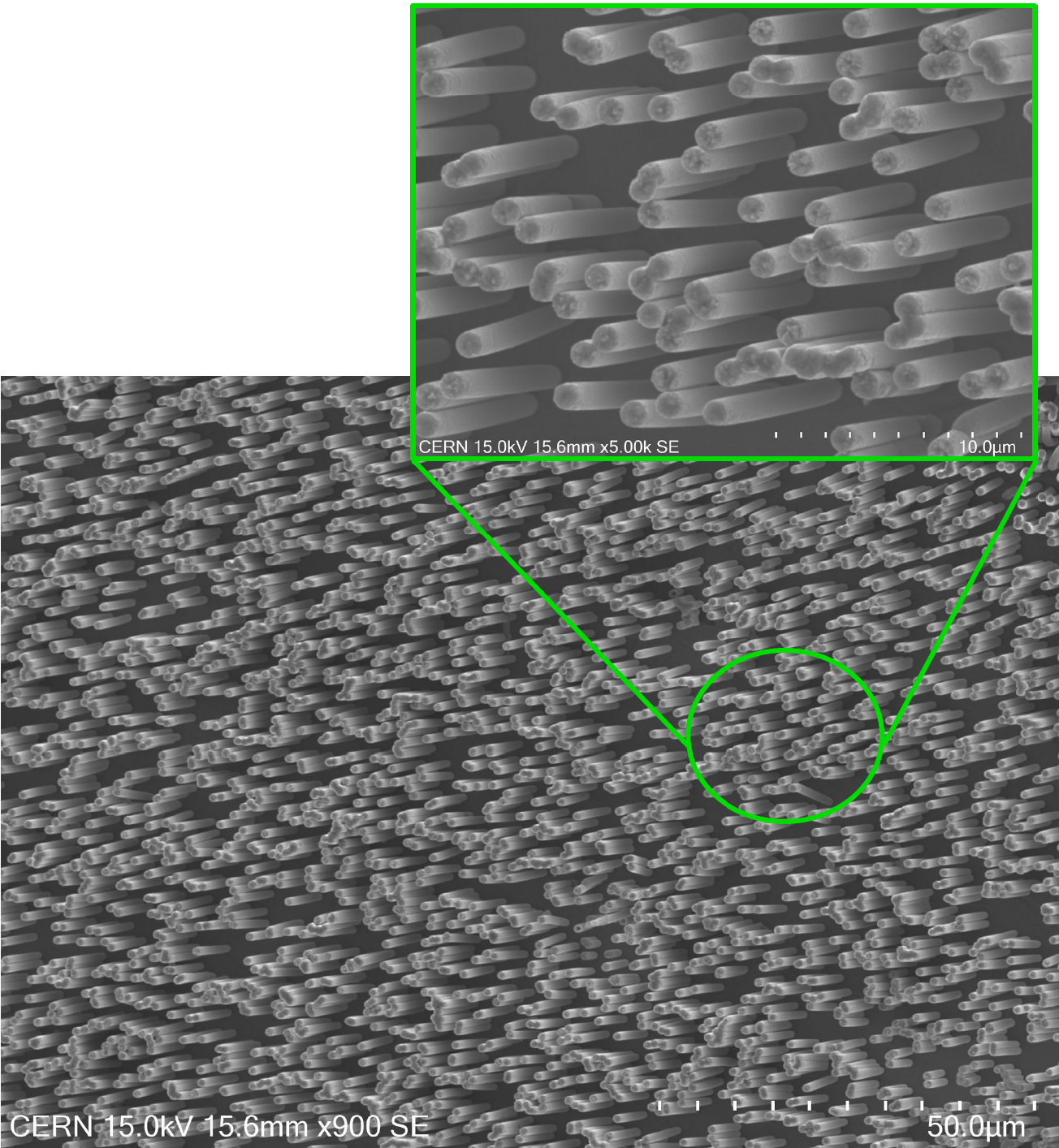}
 \includegraphics[width=0.38\textwidth]{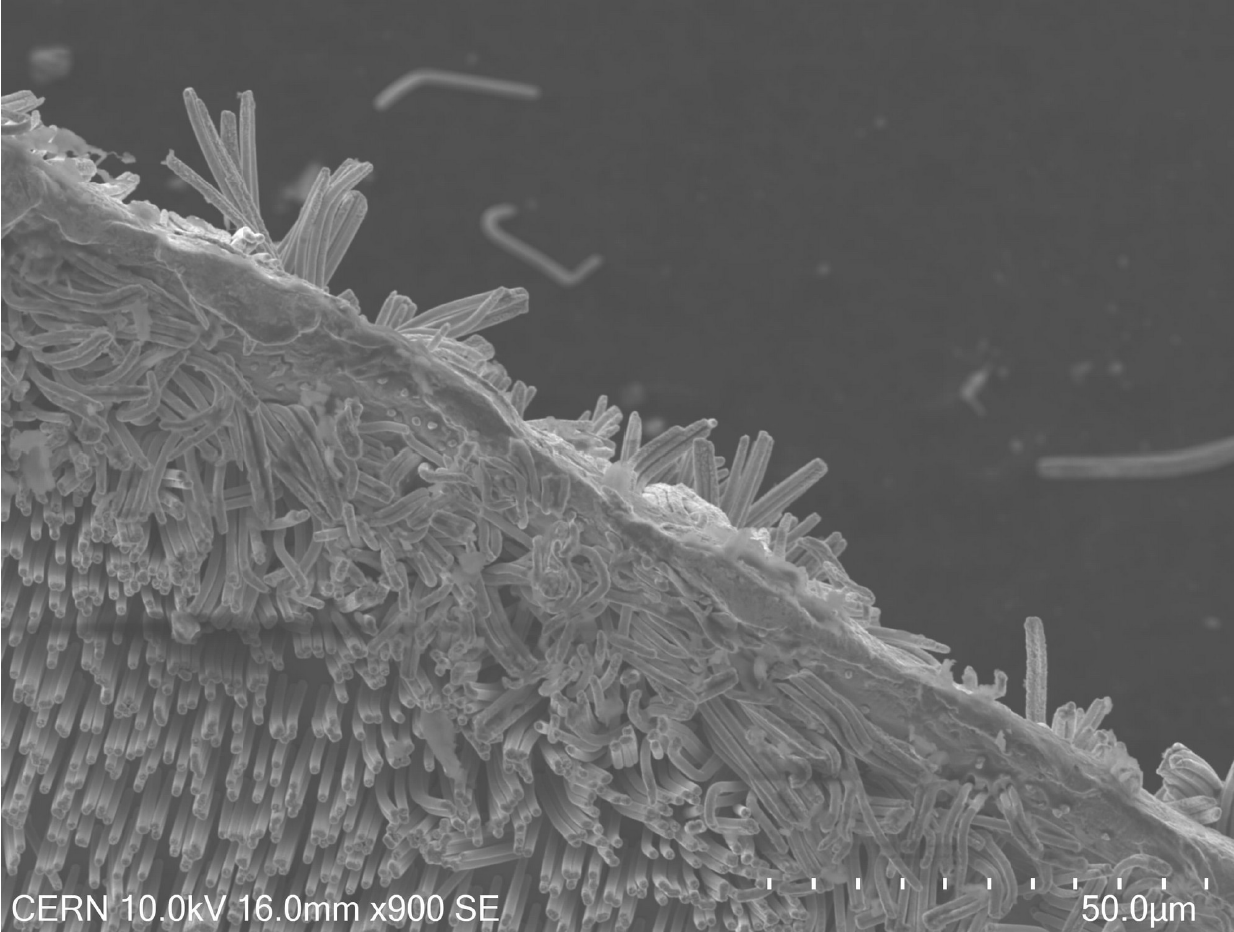}
\caption{NW tape used for the glue-assisted bonding (Cu wires, about 1~\textmu m in diameter and
30~\textmu m long). Left: scanning electron microscope image of the
NW structure with a magnified inset. Right: NWs grown on a carrier foil. Scale bars: 50~\textmu m
(inset 10~\textmu m). The wire length has a tolerance of $\pm 5$~\textmu m.}
\label{fig:nw}
\end{figure}

The NW tape consists of Cu NWs on both faces of a carrier foil with a Cu core
as shown in figure~\ref{fig:nw}. The wires are produced by galvanic deposition, with diameters of
30~nm to 4~\textmu m and lengths of 1 to 50~\textmu m. Au, Ag and Ni as wire materials are also
possible~\cite{nanowired}. Their compliance accommodates local surface roughness, and in
contact they provide parallel metallic paths for heat and electrical current. The tape for
the glue-assisted bonding has wires of about 1~\textmu m diameter and
30~\textmu m length, whereas the tape for the sintered bonding has wires of about 100~nm
diameter and 30~\textmu m length. The tape can be cut with ordinary scissors. In
principle, any tool that can structure a thin metal sheet can be used. The wire length of
both tapes has a tolerance of $\pm 5$~\textmu m.

Both bonding routes require pressure to bring the wires into contact with the mating
surfaces.
\paragraph{Sintered bonding.} The tape is placed between the mating surfaces, here the Cu
backside of the silicon and the Cu heat sink, and pressed at more than 10~MPa and more than
170~$^\circ$C \cite{nanowired}.
This forms a fully metallic bond on both sides. Pressure and temperature have to be compatible with the
device and its support. The absence of an organic adhesive is expected to be attractive
for radiation-tolerant assemblies, which remains to be verified.
\paragraph{Glue-assisted bonding.} An adhesive, in a first try Araldite~2011, is introduced into the
interface and the assembly is pressed at 1~MPa at room temperature. The wires provide
conductive paths across the bond line, while the cured adhesive provides mechanical
attachment.

\section{Thermal transport measurements}
\label{sec:thermal}

\begin{figure}[htbp]
\centering
 \includegraphics[width=0.22\textwidth]{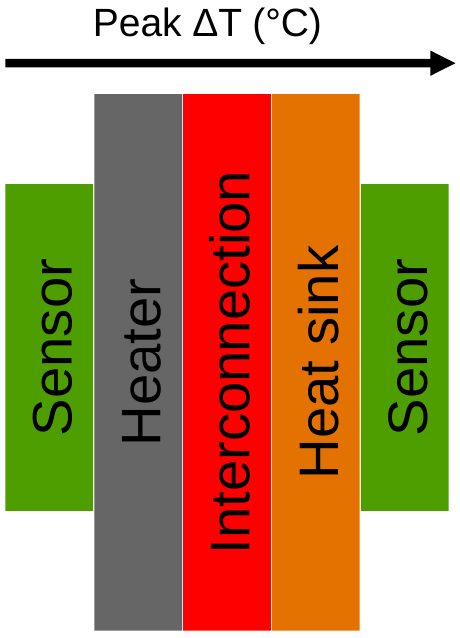}
 \includegraphics[width=0.38\textwidth]{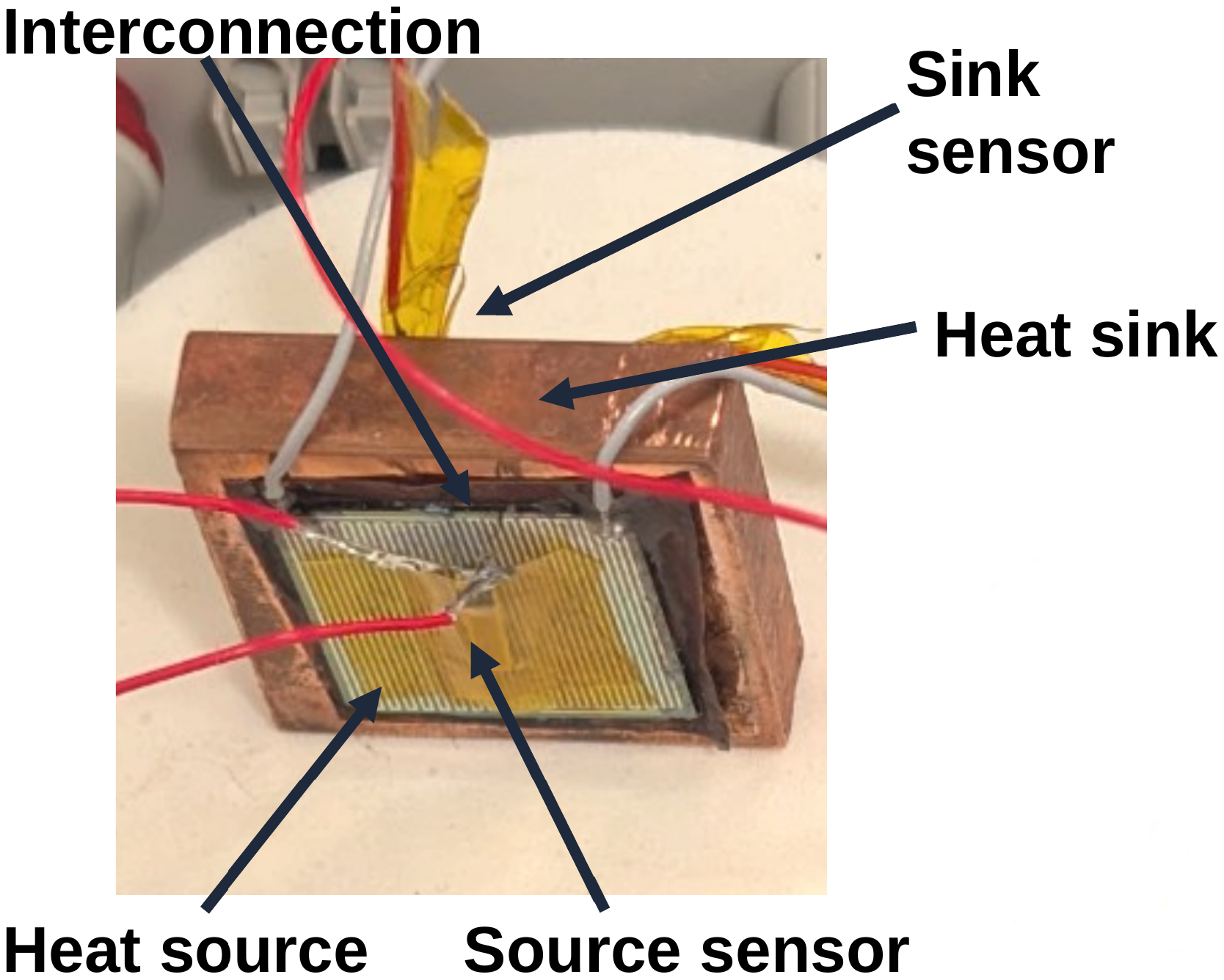}
\caption{Principle of the test setup (left) and the assembled heater--heat-sink
sample with source and sink sensors (right).}
\label{fig:setup}
\end{figure}

The interfaces were compared in an assembly of a heating element with aluminium traces on
silicon with a Cu backside (source) and a passively cooled copper heat sink of
$2 \times 2$~cm$^2$ as shown in figure~\ref{fig:setup}. The same setup was used for all
interfaces. The temperature difference $\Delta T = T_{\mathrm{source}} - T_{\mathrm{sink}}$
between the two sides of the interface is measured. Five interfaces were investigated: a
sintered NW bond, a commercial thermal paste, a commercial thermal tape, Araldite~2011, and
Araldite~2011 combined with NW tape (glue-assisted NW bond). The aim is to compare the
interfaces at bonding parameters that are applicable to ASICs: the thermal paste and the
thermal tape were applied with the same bonding pressure as the glue-assisted bond at 1~MPa and room temperature, and the sintered bond was made at a higher
pressure and temperature. The
bond-line thicknesses follow from the respective processes.

\begin{figure}[htbp]
\centering
\includegraphics[width=0.9\textwidth]{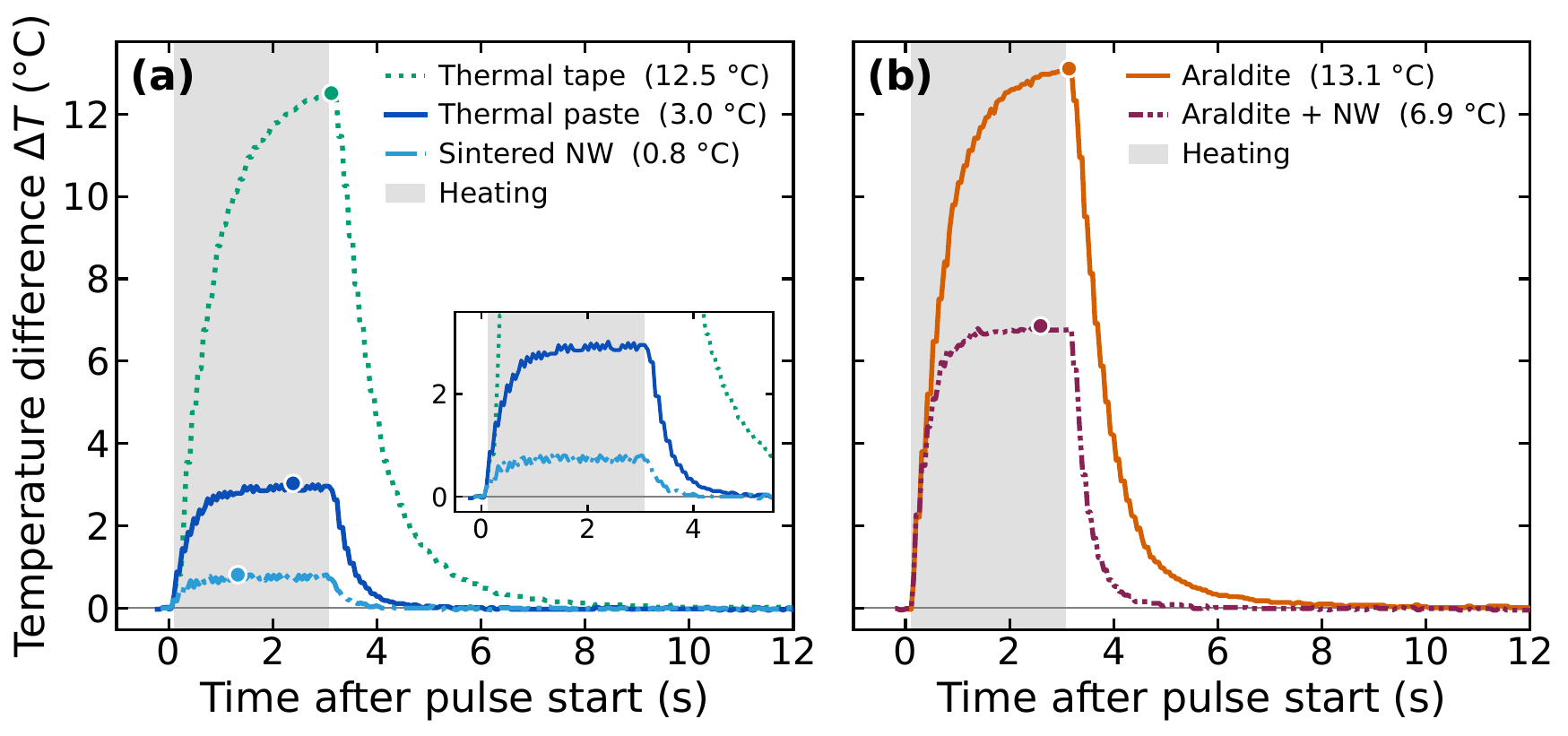}
\caption{Temperature difference $\Delta T$ between heat source and heat sink in the
pulsed-heating test with a heating cycle (3~s pulse, 30~W) for (a) the sintered NW
bond, the commercial thermal paste and the commercial thermal tape, and (b) Araldite~2011
alone and combined with NW tape (glue-assisted NW bond). Markers and legend give the peak values. The grey band marks the heating phase. Inset in (a):
enlarged view of the sintered NW bond and the thermal paste.}
\label{fig:thermal}
\end{figure}

The heater is driven with an electrical power of 30~W in a
heating cycle with a nominal pulse length of 3~s. The peak $\Delta T$ (marker in figure~\ref{fig:thermal}) is the maximum of the corrected curve, and the sensor uncertainty is
$\pm 0.05$\,\%.

The sintered NW bond gives the lowest temperature difference with a peak of
$0.81$~$^\circ$C shown in figure~\ref{fig:thermal}(a),
$3.7$ times lower than the thermal paste ($3.03$~$^\circ$C) and
$15$ times lower than the thermal tape ($12.51$~$^\circ$C). At the same
bonding pressure, the paste gives a $4.1$ times lower $\Delta T$ than the tape. In the glue-assisted route
shown in figure~\ref{fig:thermal}(b), adding NW tape to Araldite~2011 reduces the peak $\Delta T$ from
$13.11$~$^\circ$C to $6.85$~$^\circ$C, a factor of $1.91$
or $48$\,\%. $\Delta T$ of the sintered NW bond, the thermal paste and Araldite + NW
reaches a plateau in less than 2~s, whereas $\Delta T$ of Araldite and the thermal tape still
rises until the end of the pulse.

The sintered bond forms a continuous metallic path across the interface, consistent with
the lowest $\Delta T$. In the glue-assisted bond, the NWs bridge the adhesive layer,
consistent with the reduction relative to Araldite alone. The bonding process is a first
implementation with room for optimisation, and Araldite is believed to be not the optimal adhesive for
this purpose, among other reasons because of its relatively high viscosity. The glue-assisted values therefore demonstrate the
principle, and further tests with optimised adhesives are planned.

The values obtained with this setup represent a lower bound on the performance gain of
the NW bonds relative to the reference materials. The measured $\Delta T$ also contains the
thermal resistances between the interface and the temperature sensors, i.e.\ of the silicon,
the Cu backside, the Cu heat sink and the sensor contacts; these are in series with the
interface, identical in design for all samples and therefore weigh most heavily for highly
conductive interfaces such as the sintered NW bond. Conversely, heat losses to the
surrounding air bypass the interface and grow with the source temperature, so that the
$\Delta T$ of poorly conducting interfaces is underestimated. In addition, $\Delta T$ of
Araldite and the thermal tape had not yet reached a plateau at the end of the pulse, so
their steady-state values would be even higher and the improvement factors given above are
conservative.

\section{Mechanical test}
\label{sec:strength}

\begin{figure}[htbp]
\centering
\includegraphics[width=0.35\textwidth]{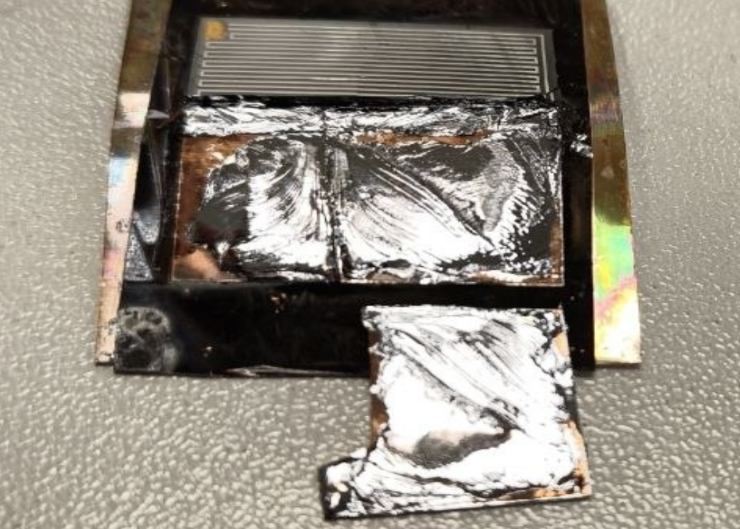}
\includegraphics[width=0.38\textwidth]{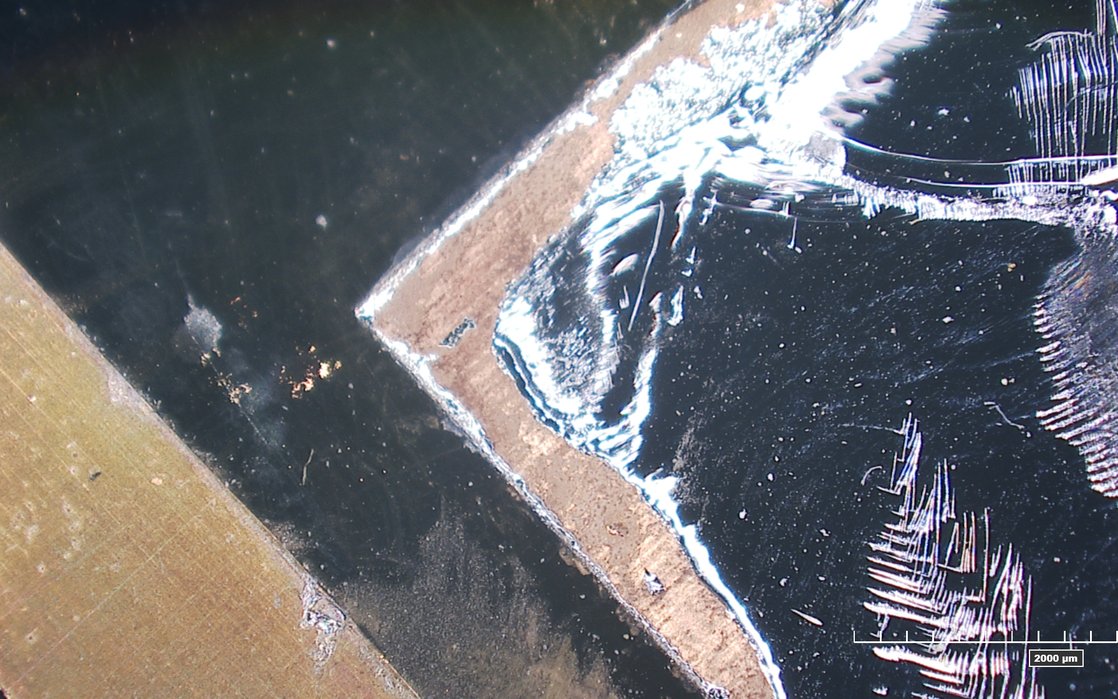}
\caption{Sintered samples. Left: adhesion in the border region of the bonded
area. Right: sample after mechanical separation, showing fracture in the
silicon rather than at the interface (scale bar 2~mm).}
\label{fig:strength}
\end{figure}

Bond adhesion was examined by manual destructive separation of bonded silicon samples. Two
sintered samples were separated in this way. In both, the silicon fractured and material
remained attached to the bonded region as seen in figure~\ref{fig:strength}. This mechanical adhesion is a key advantage over
the thermal paste, which has practically no mechanical bonding properties, and over the thermal
tape, which allows some mechanical bonding but has significantly worse thermal properties. For
glue-assisted bonds, the mechanical performance is governed primarily by the adhesive.

\section{Stack concept}
\label{sec:module}
\begin{wrapfigure}{r}{0.52\textwidth}
\vspace{-6pt}
\centering
 \includegraphics[width=0.50\textwidth]{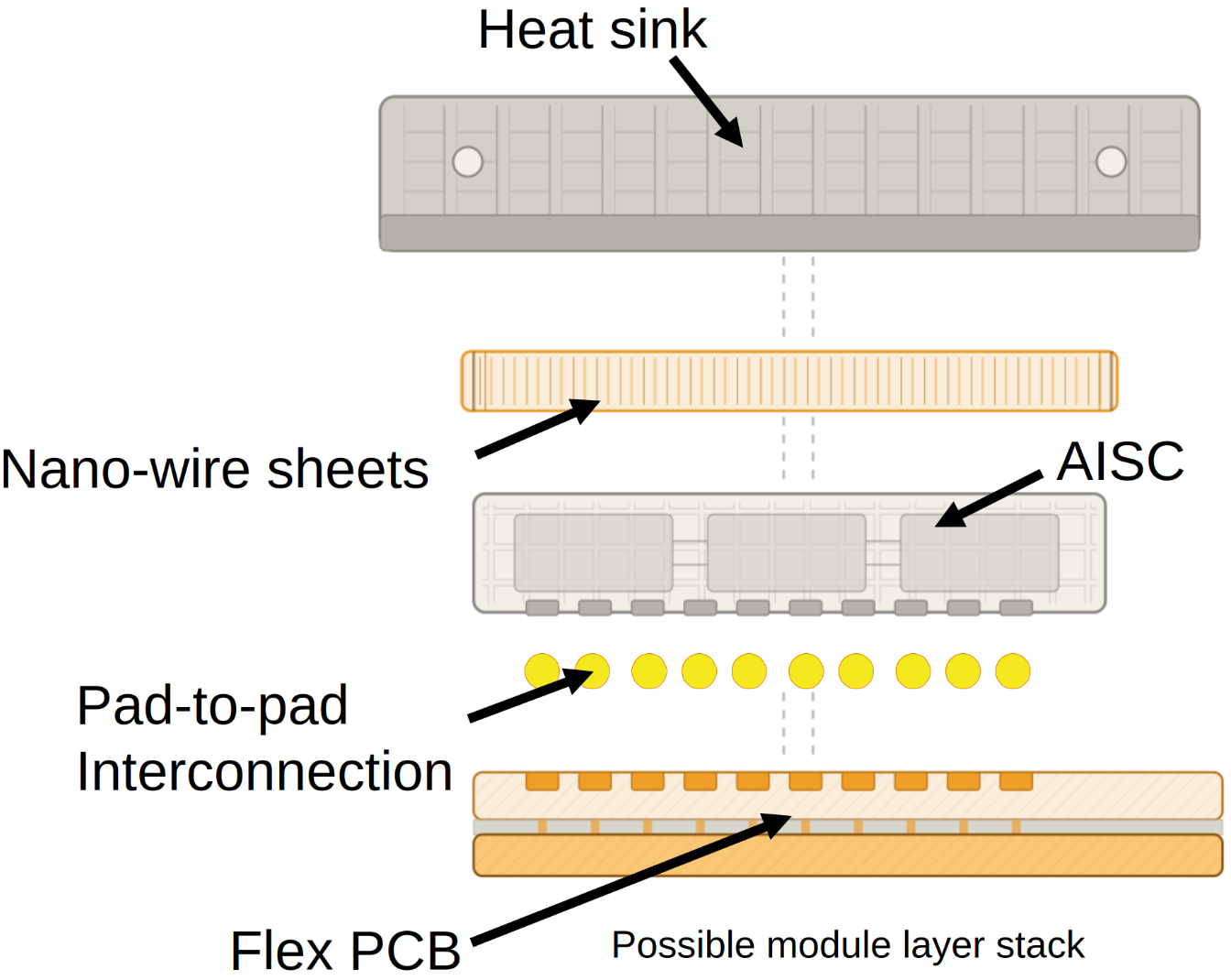}
\caption{Possible ASIC layer stack: structured NW tape bonds the ASIC to the heat sink, and
pad-to-pad interconnections connect the chip to a slim flex PCB~\cite{weick2025}.}
\label{fig:stack}
\vspace{-6pt}
\end{wrapfigure}
In combination with very thin printed circuit boards (PCBs), the interface can take over the
mechanical stability traditionally provided by the PCB, together with thermal
management, in one layer stack. In the concept of figure~\ref{fig:stack}, a structured
metallic NW tape bonds the backside of an ASIC to a heat sink. While applicable to pixel
chips, the approach is expected to be most beneficial for ASICs with high power consumption,
such as DC-DC converters or computing chips, and for the regions of pixel chips in which the
data processing takes place. With suitable backside
metallisation, the joint could also provide a backside bias or clean ground connection in
the same bonding step. This is a concept for future demonstration. The illustrated stack can make 
use of a slim two-layer flex PCB of approximately 32~\textmu m total thickness as shown in ~\cite{weick2025}.

\section{Summary and outlook}
\label{sec:summary}

NW tape was investigated in a first, qualitative concept study as a combined mechanical
and thermal interface for ASICs, with the aim of assessing the potential performance gain of
this technology. In pulsed-heating measurements, the sintered NW bond showed a clearly lower
temperature difference than a commercial thermal paste and a commercial thermal tape, and its
mechanical adhesion was demonstrated in destructive tests. Adding NW tape to Araldite~2011
also markedly reduced the temperature difference. Owing to the test setup, the measured
improvements represent a lower bound (section~\ref{sec:thermal}). The definitive performance
depends on the respective setup and bonding process and therefore has to be determined for
each experiment.

The next steps are repeated measurements on several samples, also with longer heating
pulses or in steady state, and the optimisation of the glue-assisted route, including
lower-viscosity adhesives and a comparison with thermally conductive adhesives. Further
topics are bonding onto different support materials such as ceramics and carbon-based structures, temperature
cycling, the compatibility of bonding pressure and temperature with thin devices, radiation
testing, and the bonding of ASICs and a concept module based on the proposed layer
stack.

\acknowledgments

This work was carried out in the framework of the CERN EP R\&D programme, Work
Package 1.3 (Silicon Modules)~\cite{eprnd}. The authors thank NanoWired
GmbH~\cite{nanowired} for the supply of NW samples and for technical
discussions. The NW samples were purchased. The authors declare no competing
interests.



\begin{thebibliography}{99}

\bibitem{ecfa}
ECFA Detector R\&D Roadmap Process Group,
\emph{The 2021 ECFA Detector Research and Development Roadmap},
CERN-ESU-017 (2021),
\href{https://doi.org/10.17181/CERN.XDPL.W2EX}{doi:10.17181/CERN.XDPL.W2EX}.

\bibitem{beck2020}
G.~Beck, K.~Brendlinger, Y.-H.~Chen and G.~Viehhauser,
\emph{Thermo-electrical modelling of the ATLAS ITk Strip Detector},
\href{https://doi.org/10.1016/j.nima.2020.164023}{\emph{Nucl. Instrum. Meth.} {\bf A 969} (2020) 164023}.

\bibitem{prasher}
R.~Prasher,
\emph{Thermal interface materials: historical perspective, status, and future directions},
\href{https://doi.org/10.1109/JPROC.2006.879796}{\emph{Proc. IEEE} {\bf 94} (2006) 1571--1586}.


\bibitem{barako}
M.~T.~Barako et al.,
\emph{Thermal conduction in vertically aligned copper nanowire arrays and composites},
\href{https://doi.org/10.1021/acsami.5b05147}{\emph{ACS Appl. Mater. Interfaces} {\bf 7} (2015) 19251--19259}.

\bibitem{siow}
K.~S.~Siow,
\emph{Are sintered silver joints ready for use as interconnect material in microelectronic packaging?},
\href{https://doi.org/10.1007/s11664-013-2967-3}{\emph{J. Electron. Mater.} {\bf 43} (2014) 947--961}.


\bibitem{nanowired}
NanoWired GmbH, \url{https://nanowired.de/technology-overview}
(accessed 25 October 2026).

\bibitem{weick2025}
J.~Weick et al.,
\emph{Development of a novel low-mass module flex PCB using nano-wire-based flip-chip interconnection},
\href{https://doi.org/10.1088/1748-0221/20/06/P06041}{\emph{JINST} {\bf 20} (2025) P06041}.

\bibitem{eprnd}
CERN EP Department,
\emph{Silicon-detector modules for future experiments},
Newsletter of the EP Department,
\url{https://ep-news.web.cern.ch/silicon-detector-modules-future-experiments/} (accessed 25 October 2026).

\end{thebibliography}
\end{document}